\documentclass[aps,prd,reprint,nofootinbib,superscriptaddress,floatfix]{revtex4-2}
\usepackage{amsmath,amssymb,amsthm,bm,booktabs}
\usepackage[T1]{fontenc}
\usepackage{graphicx,dcolumn,mathtools,xcolor,cancel}
\usepackage{tikz}
\usetikzlibrary{decorations.markings,decorations.pathmorphing,calc}
\usepackage{hyperref}
\hypersetup{colorlinks=true,linkcolor=blue,citecolor=blue,urlcolor=blue,pdftitle={The finite top--gluon contribution to Higgs-vacuum decay},pdfauthor={Fayez Abu-Ajamieh}}
\newcommand{\MS}{\overline{\mathrm{MS}}}
\newcommand{\tr}{\operatorname{tr}}
\newcommand{\Rea}{\operatorname{Re}}
\newcommand{\dd}{\mathrm d}
\newcommand{\cH}{\mathcal H}
\newcommand{\cK}{\mathcal K}
\newcommand{\slsh}[1]{\not\!#1}
\begin{document}
\title{The finite top--gluon contribution to Higgs-vacuum decay}
\author{Fayez Abu-Ajamieh}
\email{fayezabuajamieh@gmail.com}
\affiliation{$^1$Formerly: The Indian Institute of Science, Bangalore, India}
\begin{abstract}
The possible metastability of the electroweak vacuum depends not only on the running Higgs quartic coupling, but also on quantum fluctuations around the tunneling configuration. In this work, we calculate the finite top--gluon contribution to the two-loop action of the high-field Higgs bounce. Unlike the usual effective-potential treatment, we keep the spatial dependence of the top-quark mass throughout the exchange diagram. Using a conformal representation of the fermion propagator, we reduce the calculation to a one-dimensional integral and determine its finite $\overline{\mathrm{MS}}$ contribution, $F_2(y_t^2/|\lambda|)$, after including the Yukawa and local counterterms. We verify the renormalization-group logarithms, the integrated QCD gauge identity, asymptotic limits, and numerical consistency of the regulated expression. These checks do not replace a fully independent Feynman-diagram derivation of the finite normalization. We find a contribution beyond the known homogeneous QCD potential. We illustrate its effect on a one-loop Standard Model radius integral and quantify the sensitivity to the renormalization scale, omitted two-loop sectors, and leading gravitational corrections. The resulting rate shifts are diagnostic; they are not a complete two-loop prediction of the electroweak-vacuum lifetime.
\end{abstract}
\maketitle

\section{Introduction}\label{sec:intro}
The measured Higgs and top-quark properties raise an interesting question about the Standard Model (SM): is the electroweak vacuum absolutely stable, or could it eventually decay into a state with a much larger Higgs field? At high energies the Higgs quartic coupling can become negative, depending on the matching inputs and their renormalization-group (RG) evolution~\cite{Isidori2001,Degrassi,Buttazzo}. If this happens, the present vacuum can be metastable even though its lifetime is much longer than the age of the Universe. The decay is described semiclassically by a Euclidean bounce, whose action enters exponentially into the tunneling probability~\cite{Coleman,Callan,Devoto}.

There are two related, but different, parts of this problem. First, the SM parameters have to be matched to measured quantities and evolved to the high scale relevant for tunneling. Second, one has to calculate the quantum fluctuations about the bounce itself. Higher-order RG calculations improve the former; they do not automatically determine every finite quantum correction to the latter. The complete one-loop decay calculations of Refs.~\cite{AFS,CMSshort,CMS}, followed by improved gauge-mode counting and determinant regularization~\cite{Gauge2025,Det2025}, illustrate why both ingredients are needed. Recent higher-loop running analyses~\cite{Bednyakov2026} address a complementary source of theoretical uncertainty.

Most higher-order studies of Higgs stability use the effective potential. This is appropriate for a homogeneous Higgs background, but the bounce is not homogeneous: it varies from a large field near its center to the false-vacuum region far away. In particular, the mass of the top quark depends on position. Consequently, inserting the known two-loop effective potential into the bounce action does not necessarily reproduce the finite two-loop exchange diagram. The difference contains the effect of the spatial variation of the background, including nonlocal dependence that is absent from a strictly homogeneous potential. The two-loop SM potential itself is known~\cite{Ford,MartinGeneral,Degrassi,Buttazzo,Martin2014}; the issue addressed here is what is missing when it is used as a local approximation to the decay functional.

In this paper, we focus on a specific QCD correction: a closed top-quark loop with one exchanged gluon. This is a useful first step because it is a well-defined contribution proportional to $g_s^2$, and its homogeneous limit is fixed by the known QCD potential~\cite{Martin2014}. We retain the full position-dependent top mass and compute the finite correction in the high-field, zero-temperature, flat-space approximation. Our result is a function of the ratio $a=y_t^2/|\lambda|$. It is not a calculation of all two-loop SM contributions, nor does it include the two-loop saddle shifts in other interaction sectors.

The calculation exploits a property of the quartic bounce. Its mass profile is proportional to the conformal factor of a stereographic map from flat space to a four-sphere. The massive fermion Green function on that sphere is known~\cite{Muck}, which allows us to simplify the exchange graph without replacing the underlying physical problem by a curved-space theory. The gluon propagator remains the flat-space one, and the dimensional continuation and matter counterterms must be handled accordingly. Related methods have been applied to radiative corrections and nonlocal effects in vacuum decay~\cite{Garbrecht,Bezuglov,Ai,Carosi2025}.

It is important to distinguish our result from earlier calculations of two-loop gauge exchange diagrams on a sphere. Harris and Joshi evaluated QED amplitudes on $S^4$, and related conformal and sphere techniques have an established history~\cite{HarrisJoshi,Harris1992,Giombi}. We do not claim that the exchange topology, the conformal method, or a finite sphere amplitude is new. Our more restricted claim concerns the arbitrary-mass, false-vacuum-subtracted, flat-bounce functional with the specified $\overline{\mathrm{MS}}$ normalization. 

We first introduce the bounce and the exchange diagram in Sec.~\ref{sec:scope}. In Sec.~\ref{sec:finite} we reduce the diagram and explain how its finite renormalized value is obtained. Section~\ref{sec:checks} describes analytical and numerical checks, including what those checks do and do not establish. Sections~\ref{sec:rates} and \ref{sec:limits} then illustrate the rate correction and the effects of omitted physics. Our main result is the finite inhomogeneous QCD functional; the lifetime examples are used to show its possible numerical impact and its limitations.

\section{Bounce and two-loop functional}\label{sec:scope}
To study tunneling at field values much larger than the electroweak scale, we neglect the quadratic Higgs term. The potential then becomes approximately quartic,
\begin{equation}
 V(h)=\frac{\lambda}{4}h^4,\qquad\lambda<0.
\end{equation}
The Euclidean bounce equation $h_b''+3h_b'/r=\lambda h_b^3$, with $h_b'(0)=0$ and $h_b(\infty)=0$, has the solution
\begin{equation}\label{eq:bounce}
 h_b(r)=\sqrt{\frac8{|\lambda|}}\frac{R}{r^2+R^2},\qquad B_0=\frac{8\pi^2}{3|\lambda|}.
\end{equation}
Here $R$ is the size of the bounce and $B_{0} = S_{E}[h_{b}] - S_{E}[0]$, with $S_{E}$ being the Euclidean action. Since the classical quartic theory has no preferred scale, $B_0$ is independent of $R$. Quantum effects and running couplings lift this degeneracy, so the decay rate must include an integral over the bounce size~\cite{AFS,CMS}. In the approximation used here the reference configuration is $h=0$; it represents the high-field limit of the false vacuum, not the physical electroweak minimum at exactly zero Higgs field.

We define
\begin{equation}
 a=\frac{y_t^2}{|\lambda|},\quad q=2\sqrt a,\quad L=\ln(\mu R),\quad\kappa=\frac1{16\pi^2}.
\end{equation}
The induced mass is
\begin{equation}
 m_t(r)=\frac{y_th_b(r)}{\sqrt2}=\frac{q}{R[1+(r/R)^2]}.
\end{equation}
The ratio $a$ controls the strength of the top mass in units of the bounce scale, while $L$ records the arbitrary renormalization scale. We use $\MS$ Lagrangian couplings throughout, with ordinary (non-GUT-normalized) hypercharge $g_Y$. Our Euclidean gamma matrices satisfy $\{\gamma_\mu,\gamma_\nu\}=2\delta_{\mu\nu}$ and the dimensional trace convention $\tr_D\mathbf 1=4$. Stating these conventions matters because the finite part of a dimensionally regulated fermion loop depends on how the continuation is performed.

The first contribution proportional to $g_s^2$ is obtained by expanding the fermion determinant to second order in the gluon field and contracting the two gauge insertions. After subtracting the $h=0$ reference, the resulting exchange graph is
\begin{align}\label{eq:graph}
 \Delta\Gamma^{\rm ex}_2[h]&=-\frac{g_{s,0}^2N_cC_F}{2}\int\dd^dx\,\dd^dy\,D_{\mu\nu}^{(0)}(x-y)\nonumber\\
 &\quad\times\tr_D[\gamma_\mu S_h(x,y)\gamma_\nu S_h(y,x)-(h=0)],
\end{align}

\begin{figure}[t]
\centering
\includegraphics[width=0.25\textwidth]{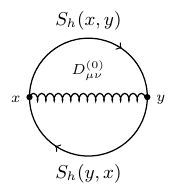}
\caption{The two-loop top--gluon exchange graph entering Eq.~\eqref{eq:graph}. Solid oriented lines denote the exact top propagators $S_h$ in the bounce background, and the curly line denotes the flat-space gluon propagator. The same graph at $h=0$ is subtracted. The background dependence is contained in $S_h$ rather than depicted by individual external Higgs insertions.}\label{fig:tg-exchange}
\end{figure}

Here $S_h=(\slsh\partial+m_t)^{-1}$ is the propagator in the spatially varying Higgs background and $N_cC_F=4$. The $1/2$ comes from expanding the determinant to second order; tracing $T^aT^a$ supplies the color factor. The Euclidean sign and normalization can be checked against the constant-mass QCD potential~\cite{Martin2014}. That comparison fixes the known homogeneous limit, but it does not determine the finite part that depends on gradients of the bounce. Pure gauge and ghost vacuum diagrams have no Higgs-background dependence at this order, while two separate quark loops connected by a single gluon vanish because $\tr T^a=0$.

An important point concerns the shift of the bounce caused by quantum corrections. At two loops, evaluating the action on the corrected bounce introduces a term quadratic in the first variation of the one-loop functional,
\begin{equation}
 B=S_0[h_b]+\hbar\Gamma_1[h_b]+\hbar^2\left\{\Gamma_2[h_b]-\tfrac12\Gamma_1'(S_0'')^{-1}\Gamma_1'\right\}+\cdots
\end{equation}
At fixed renormalized couplings, however, the one-loop Higgs functional contains no explicit factor of $g_s^2$. Therefore, the saddle-shift term shown above does not contribute to the particular $g_s^2$ sector that we calculate. The inverse Hessian is understood with the collective-coordinate zero modes projected out. This argument isolates our graph; it should not be interpreted as the absence of two-loop saddle corrections in the other SM sectors. We normalize its renormalized value as
\begin{equation}\label{eq:B2}
 B_{2,tg}=N_cC_Fg_s^2\kappa\left[F_2(a)+c_1(a)L+c_2(a)L^2\right].
\end{equation}
The function $F_2(a)$ is the finite contribution at $L=0$, while the terms $c_1L$ and $c_2L^2$ restore the explicit scale dependence. A positive $B_{2,tg}$ decreases the fixed-radius tunneling weight $e^{-B}$. We will distinguish this action correction from the physical, order-complete decay rate throughout.

\section{Finite inhomogeneous contribution}\label{sec:finite}
\subsection{Propagator and angular reduction}
We begin with the fermion propagator, which is the main obstacle in an inhomogeneous two-loop diagram. Distances can first be measured in units of the bounce radius, so we set $R=1$. The mass then takes the simple form $m_t(x)=\sqrt a\,\Omega(x)$, where $\Omega(x)=2/(1+x^2)$. This is precisely the stereographic conformal factor. Under the corresponding Weyl transformation, the Dirac operator becomes
\begin{equation}
 \slsh\partial+\sqrt a\,\Omega=\Omega^{5/2}(\slsh\nabla_{S^4}+\sqrt a)\Omega^{-3/2}.
\end{equation}
The reason for using this transformation is that the Green function of a constant-mass Dirac operator on $S^4$ is known~\cite{Muck}. After mapping back to flat space, the result depends on the pair of points through the following convenient variables:
\begin{equation}
 P=(1+x^2)(1+y^2),\qquad t=\frac{|x-y|^2}{P},\qquad z=1-t,
\end{equation}
\begin{align}
 U_a(t)&=\frac{|\Gamma(2+i\sqrt a)|^2}{2}\,{}_2F_1(2+i\sqrt a,2-i\sqrt a;3;1-t),\nonumber\\
 V_a(t)&=2U_a(t)-(1-t)U_a'(t).
\end{align}
With these definitions the original Cartesian propagator can be written as
\begin{equation}\label{eq:S}
 S_a(x,y)=\frac{\sqrt a\,U_a(t)(1+\slsh x\slsh y)+V_a(t)(\slsh x-\slsh y)}{2\pi^2P^2}.
\end{equation}
As a basic normalization check, $a=0$ gives the usual massless flat-space propagator, $(\slsh x-\slsh y)/(2\pi^2|x-y|^4)$. The propagator at arbitrary radius follows from $S_R=R^{-3}S_1$. This transformation is only a computational tool: the exchanged gluon still propagates in flat space.

The exchange diagram initially requires integrations over two four-dimensional points. Rotational symmetry removes most angular variables, but the fermion trace retains a dependence on the relative orientation of the two positions. At fixed separation, all of that dependence can be expressed through $W=(1+x\cdot y)^2/P$. Its angular average is
\begin{equation}\label{eq:A}
 A(t)=\langle W\rangle=1-\frac52t-\frac{3t^2\ln t}{2(1-t)}.
\end{equation}
The average can be obtained explicitly in stereographic coordinates. If $u_i=1-X_{i,5}$ are the two sphere coordinates, then $W=(u_1+u_2-2t)^2/(4u_1u_2)$. The elementary moments $\langle u_1^{-1}\rangle=3/2$, $\langle u_1/u_2\rangle=1+t$, and $\langle(u_1u_2)^{-1}\rangle=-3\ln t/[2(1-t)]$ lead to Eq.~\eqref{eq:A}. The pair measure becomes $\mathrm{Vol}(S^4)\mathrm{Vol}(S^3)8t(1-t)\dd t$. Thus the original exchange diagram reduces to one integral over $t$.

Combining the spinor trace, this angular measure, and the flat-space gluon propagator, we obtain the four-dimensional bare expression
\begin{align}
 \frac{B_{2,tg}^{\rm bare,4D}}{N_cC_Fg_s^2\kappa}&=-\frac23\int_0^1 H_a(t)\dd t,\label{eq:bare}\\
 H_a(t)&=t(1-t)V_a^2+2a(1-t)A(t)U_a^2-\frac{1-t}{t^3}.
\end{align}
The last term subtracts the same graph evaluated at zero top mass, so the result measures the Higgs-background dependence only. The limit $t\to0$ corresponds to coincident points and contains the ultraviolet divergences. Removing the false-vacuum graph does not remove all such divergences; those associated with the background still require renormalization.

\subsection{Subtraction and dimensional matching}
To isolate these divergences, we first expand the propagator near $t=0$. The hypergeometric function $U_a(t)$ obeys the differential equation
\begin{equation}
 t(1-t)U_a''+(2-5t)U_a'-(4+a)U_a=0.
\end{equation}
The source normalization fixes the coefficient of the leading $1/t$ singularity. Its expansion can be written as $U_a=t^{-1}+\sum_{n\geq0}t^n(b_n\ln t+c_n)$, where
\begin{equation}
 b_0=a+1,\quad c_0(a)=(a+1)[2\Rea\psi(2+i\sqrt a)+2\gamma_E-1].
\end{equation}
Substituting this expansion into the exchange kernel, we find that the more severe $t^{-3}$ and $t^{-2}$ terms cancel. The remaining singularity is
\begin{equation}
 H_a(t)=\frac{3a}{t}\left[(a+1)\ln t+c_0(a)+\frac{a-3}{2}\right]+O(\ln^2t).
\end{equation}
Subtracting these terms inside the integral gives a finite four-dimensional quantity, which we denote by $\cH(a)$:
\begin{align}\label{eq:Hcal}
 \cH(a)=-\frac23\int_0^1\dd t\bigg\{H_a(t)-\frac{3a}{t}\bigg[&(a+1)\ln t\nonumber\\[-1mm]
 &+c_0(a)+\frac{a-3}{2}\bigg]\bigg\}.
\end{align}
The distinction between $\cH(a)$ and the renormalized two-loop answer is essential. The subtraction above is designed to make a four-dimensional integral finite, but it does not specify the finite $\MS$ counterterm. For example, an $O(\epsilon)$ term in a dimensionally continued Dirac trace can multiply a $1/\epsilon$ divergence and leave a finite contribution. Thus neither the subtraction in Eq.~\eqref{eq:Hcal} nor the RG logarithms alone determine $F_2(a)$.

We therefore regulate the original exchange diagram in $d=4-2\epsilon=2\nu$ dimensions, keeping the dimension-one top-mass profile fixed. Equivalently, we take $h_d=\mu^{-\epsilon}(e^{\gamma_E}/4\pi)^{-\epsilon/2}h_{4D}$. The continued spinor functions involve $\Phi_d={}_2F_1(\nu+i\sqrt a,\nu-i\sqrt a;\nu+1;z)$ and $J_d=\nu\Phi_d+z\Phi_d'$, with normalization
\begin{equation}
 N_d=\frac{|\Gamma(\nu+i\sqrt a)|^2}{2\pi^\nu\Gamma(\nu+1)P^\nu}.
\end{equation}
The corresponding Dirac contraction takes the form
\begin{equation}
 K_d=4N_d^2P\{a\Phi_d^2[4W+(d-4)z]+(d-2)tJ_d^2\}.
\end{equation}
The term proportional to $d-4$ disappears if one sets $d=4$ at the beginning, but it can produce a finite result after multiplication by a pole. The same is true of the residual dimensional factor $P^\epsilon$ in the angular measure. These are precisely the contributions that must be retained when extracting the finite $\MS$ correction. Appendix~\ref{app:dim} provides the full regulated kernel and analytic endpoint add-backs.

The required counterterms~\cite{Martin2014} are
\begin{align}
 \frac{\delta y_t}{y_t}&=-\frac{3C_Fg_s^2\kappa}{\epsilon},\\
 \delta Z_h^{(2)}&=N_cC_Fg_s^2y_t^2\kappa^2\left(\frac3{\epsilon^2}-\frac5{2\epsilon}\right),\\
 \delta\lambda_{\rm loc}^{(2)}&=N_cC_Fg_s^2y_t^4\kappa^2\left(\frac6{\epsilon^2}-\frac2\epsilon\right).
\end{align}

\begin{figure}[t]
\centering
\includegraphics[width=0.92\columnwidth]{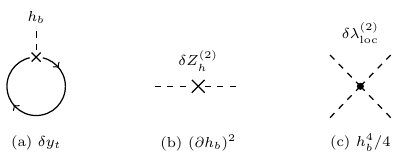}
\caption{Schematic counterterm structures required at order $g_s^2$: (a) the Yukawa insertion in the dimensionally continued one-loop top determinant, (b) the local Higgs wavefunction counterterm, and (c) the local quartic counterterm. Dashed external legs indicate background Higgs fields. Their contributions are those in Eqs.~(21)--(23); the full background dependence in (a) is encoded in the fermion loop.}\label{fig:tg-counterterms}
\end{figure}

The local quartic counterterm multiplies $h^4/4$ after the field has been renormalized. In addition, the Yukawa counterterm has to be inserted into the \emph{dimensionally continued} one-loop fermion functional as $(\delta y_t/y_t)y_t\partial_{y_t}\Gamma_{1,t}^{(d)}$. The calculation proceeds in four steps: subtract the singular terms of the regulated exchange kernel; integrate its remaining finite part and add back the singular terms analytically; include the Yukawa subdivergence and local Higgs counterterms; and only then take $\epsilon\to0$. Both the double and single poles must cancel. Their cancellation checks the renormalization bookkeeping, although it is not the same as a separate derivation of the original diagram from independent Feynman rules.

After this subtraction and matching, the desired finite function can be written compactly. Defining $u=\gamma_E-\ln2$, we find
\begin{align}\label{eq:result}
 F_2(a)=\cH(a)+a\bigg[&4(a+1)u^2+8(a+2)u+\frac{37a}{6}+\frac{81}{4}\nonumber\\
 &-(4u+5)c_0(a)\bigg].
\end{align}
The explicit scale dependence follows by replacing $u\to u+L$ in the square bracket of Eq.~\eqref{eq:result}. In particular, the coefficients of the two powers of $L$ are
\begin{align}\label{eq:logs}
 c_2&=4a(a+1),\\
 c_1&=12a f_1'(a)+\frac{10a+4a^2}{3},\\
 f_1'(a)&=\frac12+\frac23(a+1)\left[\frac43-\ln2-\Rea\psi(2+i\sqrt a)\right].\nonumber
\end{align}
The scale logarithms provide a useful but limited consistency check. Differentiating Eq.~\eqref{eq:B2} and including the running of the lower-order action reproduces the QCD part of the RG identity at the order retained. In this comparison we use $\beta_{y_t}^{(1)}=-8\kappa g_s^2y_t$ and $\beta_\lambda^{(2)}|_{g_s^2}=\kappa^2g_s^2(80\lambda y_t^2-32y_t^4)$~\cite{Martin2014}. The factor of $\lambda$ in the first term is necessary. Importantly, this test concerns the $L$ dependence and cannot by itself fix the scale-independent finite function. Numerical values of the latter are given in Table~\ref{tab:F}.

\begin{table}[t]
\caption{Finite-function benchmarks at $L=0$. Digits support numerical reproduction. The matching contribution is essential: $\cH(1)=-2.75667681678638$.}\label{tab:F}
\begin{ruledtabular}\begin{tabular}{rr}
$a$&$F_2(a)$\\\hline
$1/16$&$0.498962901695$\\
$1$&$8.794081766519$\\
$4$&$55.587554949241$\\
$16$&$1110.8855157214$\\
$64$&$38161.4578328435$
\end{tabular}\end{ruledtabular}
\end{table}

\section{Analytical and numerical checks}\label{sec:checks}
\subsection{Flat-space limits and normalization}
\begin{figure}[t]\centering
\includegraphics[width=\columnwidth]{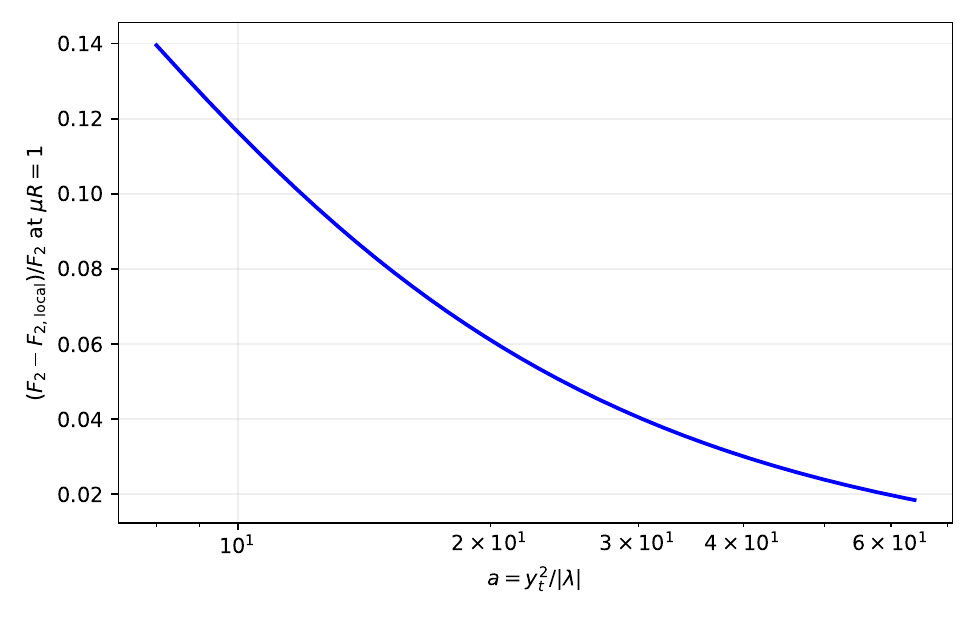}
\caption{Fraction beyond the homogeneous-potential contribution at $\mu R=1$. The effect depends on the subtraction convention and scale; a small fraction of an action coefficient can still change an exponentially small rate appreciably.}\label{fig:nonlocal}
\end{figure}

Before studying the new inhomogeneous contribution, it is useful to recover the known homogeneous result. For a constant top mass, the two-loop top--gluon graph and its counterterms give~\cite{Martin2014}
\begin{equation}\label{eq:Vlocal}
 V_{2,tg}=N_cC_Fg_s^2\kappa^2m_t^4[6\ell_t^2-16\ell_t+18],\quad\ell_t=\ln(m_t^2/\mu^2).
\end{equation}
Evaluating this local potential on the bounce and integrating over four-dimensional position space gives, at $L=0$,
\begin{equation}\label{eq:Flocal}
 F_{2,\rm local}(a)=a^2[(\ln4a)^2-6\ln4a+35/3].
\end{equation}
We define the contribution beyond this local approximation by $F_2-F_{2,\rm local}$. It contains the effect of evaluating the exchange graph in the spatially varying mass background rather than treating each point as a homogeneous vacuum. Figure~\ref{fig:nonlocal} illustrates its size at a fixed subtraction convention and scale; the ratio is not itself a physical observable.

A second useful limit is obtained when the top mass is small compared with the inverse bounce size. Expanding the fermion determinant in powers of the mass profile relates the first nonzero term to the flat-space scalar-density correlator $\langle \overline{t}t(x) \overline{t}t(y) \rangle$, which is known in perturbative QCD~\cite{Chetyrkin96,Chetyrkin,Jamin}. Defining $\ell=\ln(Q^2/\mu^2)$, this correlator is
\begin{align}
 \Pi_S(Q)=\frac{N_cQ^2}{8\pi^2}\bigg\{\ell-2+\frac{C_Fg_s^2}{16\pi^2}\bigg[-3\ell^2+17\ell\nonumber\\
 -\frac{131}{4}+12\zeta(3)\bigg]\bigg\}.
\end{align}
Convolving the correlator with the Fourier transform of the bounce mass, $\widetilde m=8\pi^2\sqrt a K_1(Q)/Q$, gives
\begin{equation}\label{eq:weak}
 F_2'(0)=4u^2+12u+\frac{169}{12}-4\zeta(3)=7.937687998\ldots .
\end{equation}
This limit includes a finite contact contribution that would be lost if one used only the scalar-current spectral function. As a check on the normalization, the corresponding one-loop convolution gives $f_1'(0)=13/18+2u/3$.

The limiting results can also be used to constrain the finite matching. The renormalizable counterterm structure implies that the difference between the full finite function and the four-dimensional subtracted kernel lies in a restricted space of functions of $a$:
\begin{equation}\label{eq:span}
 F_2-\cH=p\,a+q_2a^2+r_c a c_0(a).
\end{equation}
This statement follows from the local kinetic and quartic counterterms and the Yukawa subdivergence~\cite{Zimmermann}; it assumes no additional relevant scale or higher-dimensional finite operator. The small- and large-$a$ behavior of the unmatched kernel is
\begin{align}
 \cH'(0)&=-\frac76-4\zeta(3),\\
 \frac{\cH(a)}{a^2}&=\ln^2a+(4\gamma_E-1)\ln a+4\gamma_E^2-2\gamma_E+\frac12+o(1).
\end{align}
The large-\(a\) behavior in Eq. (33) follows from the short-distance region \(t\sim 1/a\). Introducing \(s=at\), the fermion propagator reduces to expressions involving modified Bessel functions. The corresponding Mellin integrals yield the asymptotic coefficients in Eq. (33), as detailed in Appendix~\ref{app:limits}. This is a leading large-mass asymptotic expansion, rather than a derivative expansion valid throughout the bounce profile.

Combining the small-$a$ correlator, the homogeneous QCD potential, the large-$a$ limit, and the allowed counterterm structure determines $p=4u^2+16u+81/4$, $q_2=4u^2+8u+37/6$, and $r_c=-4u-5$. These are the coefficients obtained from the dimensional matching in Sec.~\ref{sec:finite}. Their equality is an \emph{internal consistency check}, not an independent reconstruction of the full exchange graph: the limiting reconstruction shares its underlying propagator and subgraph classification with the direct calculation.

\subsection{Integrated QCD gauge identity}
An important consistency check is that the top–gluon contribution must be independent of the gluon gauge-fixing parameter. In a general covariant gauge, the propagator contains an additional longitudinal term proportional to \((1-\xi_s)k_\mu k_\nu/k^4\). Since the Higgs background is a QCD color singlet, this term should not contribute to the integrated background-dependent effective action.

To verify this explicitly, we retain the longitudinal contribution in dimensional regularization. After performing the angular integrations, we find that its kernel can be expressed as a total derivative,

\[
\mathcal K_g(t)=
\frac{d}{dt}
\left\{
tz^\nu T
\left[
azF^2-t(J^2-J_0^2)
\right]
\right\},
\]

where the functions \(F,J,J_0,T\) are defined in Appendix A. The expression follows from the differential equations satisfied by the fermion propagator and the angular kernel.

The boundary contributions at \(t=0\) and \(t=1\) vanish for \(1/2<\epsilon<2/3\). Consequently, the integrated longitudinal contribution is zero, and this cancellation is preserved by analytic continuation to four dimensions. Direct numerical integration confirms the cancellation, with residuals below \(5\times10^{-14}\).

We thus verify that the calculated top–gluon contribution is independent of the QCD covariant-gauge parameter. This result provides a nontrivial consistency check of the propagator and regulated exchange kernel, but does not independently determine the gauge-independent finite normalization of the two-loop diagram.

\subsection{Intermediate-mass and numerical checks}
We also test the construction at intermediate values of $a$, where neither limiting expansion is sufficient. First, the coordinate-space propagator is checked against the Dirac equation and the delta-function source. A separate radial construction determines the Green function from solutions regular at the origin and selected at infinity. Explicit Clifford matrices test the Dirac trace, and numerical orientation integrals test Eq.~\eqref{eq:A}. Finally, evaluating the dimensional kernel at nonzero positive and negative $\epsilon$ and taking the regulator to zero reproduces Eq.~\eqref{eq:result} for the benchmark parameters. These tests are implemented in the accompanying code.

A stronger test of the \emph{nonpolynomial} part of the graph is obtained without performing the angular average. We choose four weights obeying $\sum_iw_i a_i=\sum_iw_i a_i^2=\sum_iw_i a_ic_0(a_i)=0$. These combinations cancel the three finite counterterm directions in Eq.~\eqref{eq:span}, leaving an ultraviolet-finite combination of the bare exchange graphs. Direct three-variable integration agrees with the reduced representation to within $4\times10^{-9}$ for the sample sets $(1,4,16,64)$ and $(8,12,18,28)$. The result tests the spatially dependent kernel, but it is deliberately insensitive to the remaining finite matching polynomial.

As an additional numerical cross-check, we do not evaluate the hypergeometric functions directly. Instead, we solve the differential equations obeyed by the propagator coefficients. With $x=\ln t$, $\widehat U=tU$ and $\widehat V=t^2V$, they become
\begin{equation}
 \frac{\dd\widehat U}{\dd x}=\frac{(1+t)\widehat U-\widehat V}{1-t},\qquad
 \frac{\dd\widehat V}{\dd x}=-at\widehat U.
\end{equation}
We begin with a regular solution at $t=1$ and use two-solution Frobenius matching at small $t$ to recover the source coefficient and $c_0(a)$. This avoids imposing either the gamma-function normalization or the digamma expression as numerical input. The ODE and special-function evaluators agree to within $3\times10^{-11}$ over the tested values $1/16\leq a\leq64$. They share the same reduced diagram and finite subtraction, so their agreement should not be mistaken for an independent derivation of the original Feynman diagram. Table~\ref{tab:F} provides high-precision reference values for reproducing the result; the extra digits measure numerical agreement, not precision of a complete SM lifetime. The validation files and numerical settings are included in the research package~\cite{Supplement}.

\section{Rate application and scale dependence}\label{sec:rates}
To illustrate what the finite function does to a tunneling rate, we insert it into a fixed prescription for the integral over bounce sizes. The starting point is the corrected one-loop calculation, which includes Higgs, top, $W$, and $Z$ fluctuations, zero modes, Goldstones and ghosts~\cite{AFS,CMS,Det2025}. We use the transverse gauge-mode degeneracy $j(j+2)$~\cite{Gauge2025}. Light Yukawa couplings are included in the running, although their fluctuation determinants are neglected. Writing $Q=R^{-1}$ and initially choosing $\mu=Q$, the rate per four-volume in this prescription is
\begin{align}\label{eq:rate}
 \gamma_{1L+tg}=2\pi^2\int_{\mathcal D}\dd\ln Q\,Q^4\exp\big[&-B_0(Q)-B_1^{\rm corr}(Q)\nonumber\\
 &-B_{2,tg}(Q)\big].
\end{align}
The factor $Q^4$ is the Jacobian of the size integral, $\dd R/R^5$, and the collective-coordinate group volume is included only once. In particular, the zero-mode normalization and $(B_0/2\pi)^2$-type factors already appear in $B_1^{\rm corr}$, whose individual blocks are given in Appendix~\ref{app:baseline}.

A caution about the two-loop term is necessary. In a strict expansion to the order computed, one would replace $e^{-B_{2,tg}}$ by $1-B_{2,tg}$ in the one-loop radius weight. That truncated expression can become negative when the correction is numerically large. For illustration, Eq.~\eqref{eq:rate} instead exponentiates the \emph{partial} action that we have retained. We use the same convention in all comparisons below, but this is not a controlled resummation of the missing higher-loop contributions and should not be interpreted as an order-complete prediction.

For a concrete example, we use the published matched SMDR v1.3 input at $172.4$ GeV~\cite{SMDR,SMDRcode}:
\begin{align}
 (g_s,g_2,g_Y)&=(1.16350130,0.64759346,0.35859480),\nonumber\\
 (y_t,\lambda)&=(0.93097155,0.12629692).
\end{align}
The quoted physical input labels are $M_t=172.4$ GeV, $M_h=125.20$ GeV and $\alpha_s(M_Z)=0.1180$. We import the published matched couplings and evolve them with the specified dimensionless beta functions, including the source's light-Yukawa approximations and selected higher-order QCD terms. We do not perform a new experimental fit, nor did we run the SMDR matching executable. Historical SMDR and ELVAS comparisons provide implementation checks~\cite{ELVAS}. The flat-space domain imposes
\begin{gather}
 Q<\Lambda,\qquad\sqrt{8/|\lambda(Q)|}\,Q<\Lambda,\nonumber\\
 \Lambda=2.435\times10^{18}\ {\rm GeV},\label{eq:cut}
\end{gather}
These requirements give $Q_{\max}=8.10\times10^{16}$ GeV for the chosen input. The same physical range of $Q$ is retained when the renormalization scale changes; only the scale at which the running couplings and explicit loop logarithms are evaluated is varied, $\mu=e^LQ$. Thus a scale comparison does not inadvertently change the integration domain.

\begin{table}[t]
\begin{ruledtabular}\begin{tabular}{rrrr}
$\mu R$&$\ell_{\gamma,1L+tg}$&$\Delta\ell_\gamma$&$\gamma_{1L+tg}/\gamma_{\rm local}$\\\hline
$1/2$&$-1093.3013$&$-11.9191$&$0.205$\\
$1$&$-1092.8718$&$-4.8384$&$0.484$\\
$2$&$-1092.8680$&$-2.7530$&$0.653$
\end{tabular}\end{ruledtabular}
\caption{Scale-dependent comparisons on the same benchmark domain. $\ell_\gamma=\log_{10}[\gamma/({\rm Gyr}^{-1}{\rm Gpc}^{-3})]$; $\Delta\ell_\gamma$ compares the partial two-loop result with the one-loop baseline at the same scale. $\gamma_{\rm local}$ includes only the homogeneous QCD term on that baseline.}\label{tab:scale}

\end{table}

\begin{figure}[t]\centering\includegraphics[width=\columnwidth]{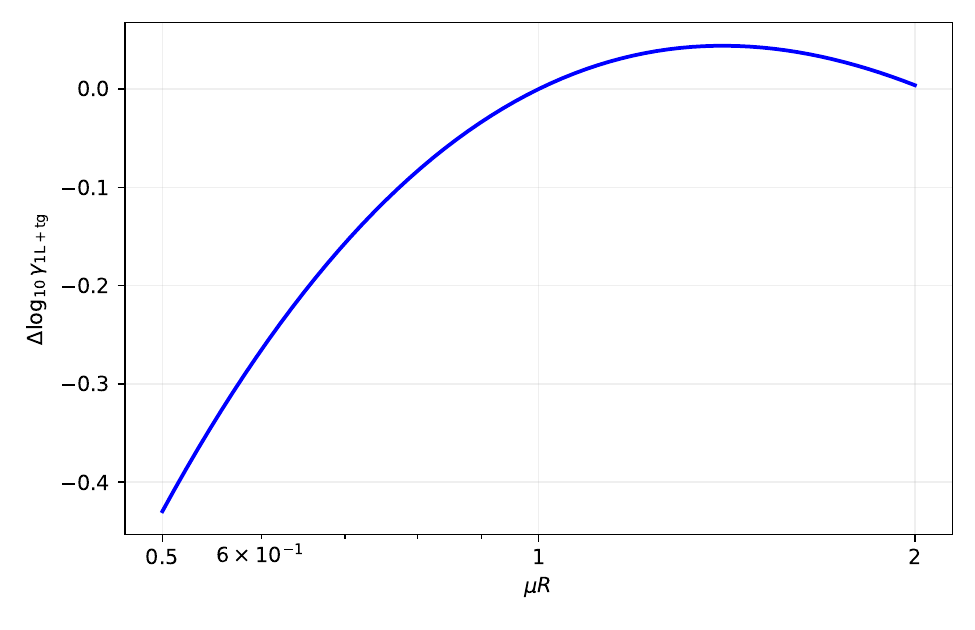}
\caption{Continuous scale variation of the partial two-loop rate relative to its $\mu R=1$ value, with the physical radius domain held fixed. The interior maximum is included in Eq.~\eqref{eq:envelope}. Other two-loop sectors and ultraviolet physics are outside this envelope.}\label{fig:scale}\end{figure}

Table~\ref{tab:scale} shows two different quantities: the absolute rate in the retained approximation and its shift relative to the one-loop baseline evaluated at the \emph{same} scale. Because the QCD term is only a subset of the two-loop action, the latter shift need not be stable under a scale variation. Scanning continuously over $1/2\leq\mu R\leq2$ gives an interior maximum near $\mu R\simeq1.4$ and the range
\begin{equation}\label{eq:envelope}
 -1093.3013\leq\ell_{\gamma,1L+tg}\leq-1092.8278,
 \qquad\tfrac12\leq\mu R\leq2.
\end{equation}
The width is about $0.47$ decades, with a displacement of approximately $[-0.43,+0.04]$ decades relative to $\mu R=1$. The three selected scales in Table~\ref{tab:scale} do not include the interior maximum; the continuous result is shown in Fig.~\ref{fig:scale}. This small envelope measures the residual scale variation of a specified partial action. It cannot be used as an error bar for the physical lifetime, because the missing sectors need not have small finite terms.

For this specific benchmark and radius domain, the central $99\%$ of the weight lies between $6.50\times10^{16}$ and $8.10\times10^{16}$ GeV. The exact relationship between the one-loop and partial two-loop integrations is
\begin{equation}\label{eq:weight}
 \frac{\gamma_{1L+tg}}{\gamma_{1L}}=\left\langle e^{-B_{2,tg}(Q)}\right\rangle_{1L}.
\end{equation}
Because the integral is concentrated near the upper end of the allowed range, evaluating $-B_{2,tg}(Q_{\max})/\ln10\simeq-4.81$ gives a useful estimate of the shift, compared with $-4.84$ from the complete integral. However, removing the restriction on the central field while keeping $Q<\Lambda$ changes the result by approximately $6.3$ decades. This demonstrates that the cutoff is part of the definition of the illustrative calculation, not a substitute for ultraviolet physics.

\section{Omitted contributions and physical interpretation}\label{sec:limits}
\subsection{Local estimates of other two-loop sectors}
How reliable is the rate illustration if other two-loop contributions are omitted? At the endpoint the running couplings are $(g_s,g_2,g_Y,y_t)=(0.5151,0.5187,0.4553,0.4070)$ and $\lambda=-0.0088489$. For these values, the action contributions are $B_0\simeq2974$, $B_1\simeq65$ and $B_{2,tg}\simeq11$. The numerical ratio $B_{2,tg}/B_1\simeq0.17$ alone does not show that the QCD sector dominates all other two-loop terms.

We can estimate the possible size of missing contributions using the \emph{known} two-loop SM effective potential~\cite{Ford,MartinGeneral,Buttazzo,Martin2014}. We implement the terms of Eq.~(107) of Ref.~\cite{Buttazzo} in its leading-small-$\lambda$ approximation inside loops, while retaining the nonzero negative quartic in the external bounce. This is a Landau-gauge diagnostic that omits finite-$\lambda$ loop terms and light-Yukawa effects. At fixed field normalization we write
\begin{equation}
 V_2(h)=\frac{\kappa^2h^4}{4}E(w),\qquad w=\ln(h^2/\mu^2).
\end{equation}
The logarithm $w$ is restored consistently in each field-dependent mass. Since the known potential is quadratic in $w$, $E(w)=Aw^2+Bw+C$, its integral over the quartic bounce can be performed analytically:
\begin{align}\label{eq:localintegral}
 B_{2,\rm local}&=\frac{8\pi^2\kappa^2}{3\lambda^2}
 \left[A(\bar w^2+13/9)+B\bar w+C\right],\nonumber\\
 \bar w&=\ln\frac8{|\lambda|}-2L-\frac53.
\end{align}
This result follows from the normalized radial weight $6z(1-z)\dd z$, with $z=(1+r^2/R^2)^{-1}$. Its logarithmic moments are $\langle\ln z\rangle=-5/6$ and $\operatorname{Var}(\ln z)=13/36$. These reproduce the $13/9$ in Eq.~\eqref{eq:localintegral} and agree with a separate radial quadrature. The local QCD limit and the leading-small-$\lambda$ RG identity provide further checks.

For the known \emph{local} electroweak contribution, we use two representations. One is a direct transcription of the finite coefficients of Ref.~\cite{Buttazzo}, including the real Clausen functions; the other evaluates the published SMDR v1.3 two-loop source expression using analytical vacuum-integral functions implemented in Python~\cite{SMDR,SMDRcode}. The scalar masses are taken to zero inside the loop approximation, but the external bounce and its negative quartic are not removed. The two implementations agree over nine scale--radius choices within $3\times10^{-13}$. At the central endpoint, we obtain $B_{2,\rm EW+mixed}\simeq8.62$ and $B_{2,\rm non\mbox{-}QCD}\simeq7.77$. We did not run the compiled SMDR or TSIL executables. This agreement checks the implementation of a previously known local potential; it does not independently derive our inhomogeneous $F_2(a)$. Details are given in Appendix~\ref{sec:finiteEWcheck}.

\begin{table}[t]
\begin{ruledtabular}\begin{tabular}{lr}
Contribution&Action\\\hline
Full inhomogeneous top--gluon&$11.08$\\
Homogeneous QCD&$10.36$\\
Beyond homogeneous QCD&$0.72$\\
Gaugeless top-Yukawa local term&$-0.85$\\
Electroweak and mixed local remainder&$8.62$\\
Total non-QCD local estimate&$7.77$
\label{tab:local}
\end{tabular}
\caption{Fixed-profile action diagnostics at $Q=Q_{\max}$ and $\mu=Q$. ``Full inhomogeneous top--gluon'' is our position-dependent result; ``homogeneous QCD'' is the known local-potential approximation to the same graph, and ``beyond homogeneous QCD'' is their difference. ``Gaugeless top-Yukawa'' is the pure Yukawa local contribution; ``electroweak and mixed'' is the remaining non-QCD local contribution from electroweak and gauge--Yukawa interactions; ``total non-QCD'' is the sum of these two estimates. The local entries use Landau gauge and leading-small-$\lambda$ loop terms, and omit nonlocal corrections and saddle shifts. The entries are not all additive.}
\label{tab:local}
\end{ruledtabular}
\end{table}

The comparison in Table~\ref{tab:local} is the most important limitation of the rate example: omitted \emph{local} two-loop pieces alone can be comparable to the computed top--gluon action. At $\mu R=1/2,1,2$, the non-QCD local estimates at the endpoint are approximately $9.7$, $7.8$ and $5.4$ action units. We do not add these numbers to Eq.~\eqref{eq:rate} as though they completed the two-loop decay functional. That would neglect their own inhomogeneous terms and the saddle shifts in the corresponding sectors. The first-$\lambda$ gaugeless correction in Ref.~\cite{Martin2014} gives a further local diagnostic of about $-0.77$ action units. The imaginary part of an analytically continued homogeneous potential is not identified with the physical tunneling rate.

The same conclusion follows at the logarithmic level. The top-Yukawa self term in $\beta_{y_t}^{(1)}\partial_{y_t}B_{1,t}$ gives $-5.86$ per unit $\ln\mu$, while the QCD Yukawa-running term and two-loop quartic term give $16.70$ and $-3.56$, respectively. Electroweak terms in the Yukawa running contribute $+7.07$ through this determinant alone. These are scale derivatives, not finite diagram estimates. Their competing signs explain why a small net scale envelope cannot bound every omitted finite contribution.

At the endpoint, the beyond-homogeneous term is $6.52\%$ of $F_2$ but changes the action by $0.72$. Its integrated full/local rate ratio is $0.484$ at $\mu R=1$ and varies as shown in Table~\ref{tab:scale}. The contribution is consequently useful without being either a universal factor-of-two correction or the dominant missing physics.

\subsection{Relation to effective-potential prescriptions}\label{sec:effpot}
The local term in Eq.~\eqref{eq:Vlocal} is established prior work. Precision stability analyses using a two-loop potential~\cite{Degrassi,Buttazzo} include such local information, but this statement must be separated from the treatment of the decay rate. For example, the lifetime discussion in Ref.~\cite{Buttazzo}, Sec.~6.3, uses the running quartic and a one-loop action; its NNLO stability analysis does not establish a complete two-loop inhomogeneous rate.

For a specified prescription $\lambda_{\rm eff}=\lambda+\delta\lambda_1+\delta\lambda_2$, expansion of the classical quartic action gives
\begin{equation}
 B_0(\lambda_{\rm eff})=B_0(\lambda)+B_0'\delta\lambda_1+B_0'\delta\lambda_2
 +\tfrac12B_0''(\delta\lambda_1)^2+\cdots .
\end{equation}
This is an organization of local terms, whereas a direct effective-action calculation also contains derivative operators and saddle corrections. Adding the complete one-loop determinant and the complete $F_2$ on top of an already improved quartic would double count their overlapping local contributions unless an explicit subtraction is made. Our comparison instead uses a Lagrangian $\lambda$ and adds the known homogeneous QCD potential only in the alternative local treatment.

A choice $\mu\propto h$ can reduce local logarithms, but changing the scale in the potential alone while leaving the finite determinants and matching fixed is an inconsistent comparison. Equivalence requires expansion and matching through the same order~\cite{AFSpot,AFSsm}. The full--local difference tabulated here refers specifically to the common constant $\mu R$ prescription, not to every field-dependent-scale calculation in the literature.

\subsection{Leading gravitational diagnostic}\label{sec:gravity}
Gravity can alter the radius distribution before any precision lifetime is assigned~\cite{IsidoriGravity,Salvio,Rajantie}. Define the nonminimal coupling by
\begin{equation}
 S_E\supset-\frac12(\overline M_{\rm Pl}^2+\xi_hh^2)\mathcal R,
\end{equation}
where $\xi_h$ is non-minimal Higgs-gravity coupling. With Euclidean curvature term $-\frac12(\overline M_{\rm Pl}^2+\xi_h h^2)\mathcal R$, the conformal value is $\xi_h=-1/6$\footnote{the other convention is $+1/6$ .}. Using the reduced Planck mass and $Q=R^{-1}$, the leading perturbative gravitational correction to the quartic bounce is Eq.~(2.14) of Salvio et al.~\cite{Salvio} in the same curvature convention:
\begin{equation}\label{eq:gravity}
 \Delta B_{\rm grav}(Q)=\frac{32\pi^2(1+6\xi_h)^2Q^2}{45\lambda(Q)^2\overline M_{\rm Pl}^2}.
\end{equation}
At the upper endpoint in Eq.~\eqref{eq:cut}, $h_b(0)=\overline M_{\rm Pl}$ and minimal coupling gives $\Delta B_{\rm grav}=99.14$, compared with $B_{2,tg}=11.08$. The ratio to $B_0$ is $1/30$. A modest relative action correction can therefore be much larger than the QCD contribution in the exponent. This leading insertion is an expansion in gravitational backreaction about the flat-space bounce; a small ratio $\Delta B_{\rm grav}/B_0$ does not alone certify convergence of the perturbative expansion or the accuracy of the exponentially sensitive rate.

\begin{figure}[t]\centering\includegraphics[width=\columnwidth]{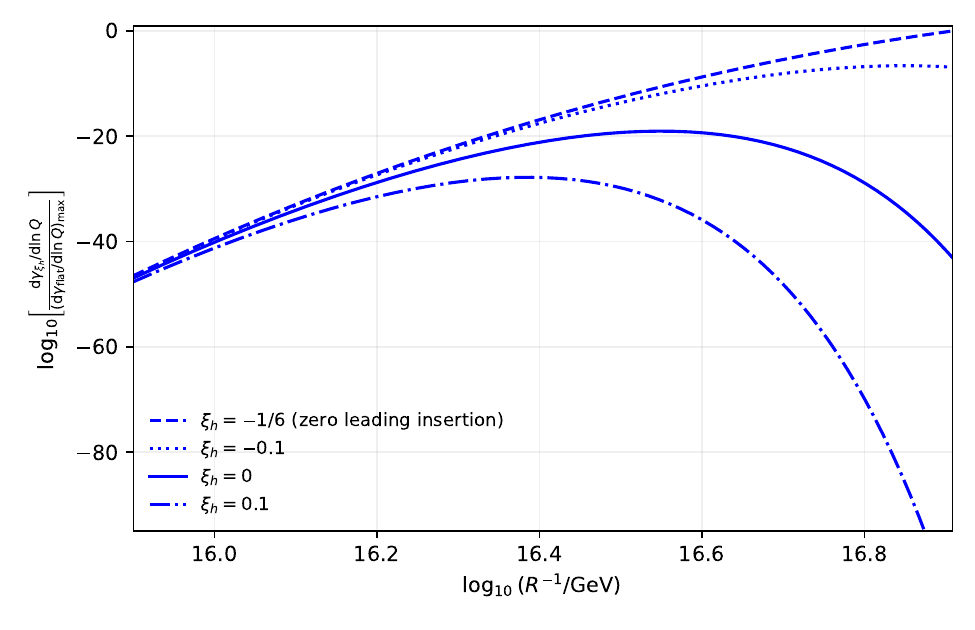}
\caption{Radius densities after inserting the known leading gravitational action, normalized to the flat-space peak. The zero leading insertion at $\xi_h=-1/6$ uses our curvature-sign convention. The curves retain the same flat-space fluctuation factors.}\label{fig:gravity}\end{figure}

Evaluating gravity only at the old endpoint would miss its effect on the preferred radius. As a diagnostic we add Eq.~\eqref{eq:gravity} to the existing action and reintegrate over the same domain, holding $\xi_h$ constant. Table~\ref{tab:gravity} and Fig.~\ref{fig:gravity} show the resulting displacement. Within this fixed-family leading-insertion prescription, for minimal coupling the peak moves to $3.54\times10^{16}$ GeV and the rate decreases by $18.27$ decades, rather than the approximately $43$ inferred by dividing the old endpoint action by $\ln10$. These are numerical outputs of the prescribed approximation, not controlled uncertainties or predictions from a self-consistent Einstein--Higgs bounce.

To isolate QCD after this redistribution, let $\gamma_g$ contain $B_0+B_1^{\rm corr}+\Delta B_{\rm grav}$ and $\gamma_{g+tg}$ include $B_{2,tg}$ as well. Then
\begin{equation}\label{eq:qcdgravity}
 \Delta_{tg}^{(g)}(\xi_h)=\log_{10}\frac{\gamma_{g+tg}}{\gamma_g}
 =\log_{10}\left\langle e^{-B_{2,tg}(Q)}\right\rangle_g.
\end{equation}
The same leading gravitational action appears in both rates. Table~\ref{tab:gravity} gives $-5.38$ decades for $\xi_h=0$ and $-5.83$ for $\xi_h=1/6$, compared with $-4.84$ for zero leading insertion. The QCD effect thus persists after the dominant radius moves. Changing the radius grid from 4097 to 8193 nodes changes these differences by less than $5\times10^{-10}$ decades; this is a numerical check of the insertion prescription.

\begin{table}[t]
\setlength{\tabcolsep}{3.5pt}
\begin{ruledtabular}\begin{tabular}{rrrrr}
$\xi_h$&$\Delta_g$&$\Delta_{tg}^{(g)}$&$Q_{\rm peak}$&$h_{\rm peak}/\overline M_{\rm Pl}$\\\hline
$-1/6$&$0.00$&$-4.84$&$8.10$&$1.000$\\
$-0.1$&$-5.82$&$-4.92$&$7.06$&$0.873$\\
$0$&$-18.27$&$-5.38$&$3.54$&$0.440$\\
$0.1$&$-27.08$&$-5.68$&$2.43$&$0.303$\\
$1/6$&$-31.88$&$-5.83$&$2.02$&$0.252$\\
\end{tabular}\end{ruledtabular}
\caption{Leading-gravity insertions at $\mu R=1$ on the same radius domain. $\Delta_g$ compares $\gamma_{g+tg}$ with the flat $1L+tg$ rate; $\Delta_{tg}^{(g)}$ compares with $\gamma_g$, as defined in Eq.~\eqref{eq:qcdgravity}. $Q_{\rm peak}$ is in $10^{16}$ GeV and $h_{\rm peak}$ is the central field there, after both insertions. These are fixed-family action diagnostics.}\label{tab:gravity}

\end{table}

The approximation does not recompute curved-space fluctuation determinants, mixed QCD--gravity terms, or the running of $\xi_h$. The conformal value in our sign convention is $-1/6$, where this leading expression vanishes; that limit does not eliminate ultraviolet operators in a general completion. Higher-dimensional interactions can strongly affect vacuum decay~\cite{Branchina,BranchinaSher}. Even the minimally coupled diagnostic has $h_\mathrm{peak}\simeq0.44\overline M_{\rm Pl}$, where higher-order gravitational backreaction and ultraviolet-sensitive operators may be important, so neither the $18.27$-decade shift nor the displaced peak should be turned into an ultraviolet-insensitive lifetime prediction. A coupled gravitational bounce and a specified ultraviolet theory are separate tasks.

\subsection{Input uncertainty and lifetime conventions}
Physical-input sensitivity also survives the finite QCD correction. In a separate historical study, the Alam--Martin map~\cite{Alam} converts $(M_t,M_h,\alpha_s)=(172.5\ \mathrm{GeV},125.25\ \mathrm{GeV},0.1179)$ to thirteen $\MS$ couplings at $200$ GeV. One-at-a-time historical variations~\cite{PDG} of $0.7$ GeV, $0.17$ GeV, and $0.0009$ produce changes in $\log_{10}\gamma$ ranging from tens to more than a thousand decades. The top variation uses a pole-mass extraction from cross sections, not an exact identification of a reconstruction mass with a pole mass. The full separate scan is retained in the research notes; it is neither a current joint likelihood nor an uncertainty interval attached to the different v1.3 benchmark.

The decay rate is also sensitive to uncertainties in the measured SM parameters, particularly the top-quark mass, Higgs mass, and strong coupling. A consistent uncertainty estimate requires propagating their experimental correlations through the matching conditions and RG evolution. Since the decay rate depends exponentially on the bounce action, this propagation is generally nonlinear and must also account for matching uncertainties and the definition of the top-quark mass.

Furthermore, converting the decay rate per unit four-volume, $\gamma$, into a vacuum lifetime requires a cosmological prescription. For example, Khoury and Steingasser [42] use $\tau=3H^3/(4\pi\gamma)$, with $H$ the Hubble rate, in a constant-\(H\) approximation. This differs from the dimensional timescale $\gamma^{-1/4}$. Since our calculation includes only part of the two-loop SM corrections, we present the resulting decay rates as illustrative estimates rather than precise predictions of the electroweak-vacuum lifetime.
\section{Conclusions}\label{sec:conclusions}
We have calculated the finite $\MS$ top--gluon exchange contribution to the quartic Higgs bounce, retaining the spatial variation of the top-quark mass. The result is a one-dimensional representation of $F_2(y_t^2/|\lambda|)$ and its associated scale logarithms. The calculation includes the Yukawa subdivergence and local Higgs counterterms and passes the stated RG, gluon-gauge, asymptotic and numerical consistency checks. The renormalized result is more than the integral of the known homogeneous QCD potential over the bounce.

The main physics result is the finite function, not a new precision value for the SM vacuum lifetime. For the illustrative benchmark, the contribution beyond the homogeneous approximation changes the action by approximately $0.7$ near the dominant radius. The retained rate has a scale envelope of about $0.47$ decades in the chosen domain, but omitted local two-loop terms are comparable to the QCD contribution. A leading gravitational insertion can move the dominant radius and affect the rate even more strongly. Neither observation should be interpreted as a complete two-loop or curved-space lifetime prediction.

The calculation suggests a natural extension to Higgs- and Goldstone-exchange graphs, but this is a separate problem. Their scalar operators include different conformal mass terms, zero and negative modes, mixing, and generally nonzero saddle-shift contributions~\cite{AFS,Ai}. Appendix~\ref{sec:scalarfuture} states the starting point without claiming these additional diagrams have been computed. Independently checking the finite normalization of the present exchange graph remains the most valuable verification before treating the result as fully established.

\section*{Acknowledgments}\label{sec:methods}
The author thanks SOKN Engineering for their hospitality. \textit{The use of AI disclosure}: The author employed the assistance of OpenAI ChatGPT Astra-6 to help write the code and prepare this project; however, all results were verified by the author, who takes full responsibility for the content.

\section*{Data availability}
All source code, matched Standard Model inputs, numerical benchmarks, figure data, validation records, and supporting materials accompanying this work are publicly available in the GitHub repository at \url{https://github.com/fayez0/2Gluon_loop_SM_Vacuum_Correction}. The repository includes the LaTeX manuscript, PDF figures, Python scripts, and instructions for reproducing the reported calculations.

\appendix

\section{Dimensional subtraction and finite matching}\label{app:dim}

This appendix explains how the four-dimensional subtracted integral $\cH(a)$ in Eq.~\eqref{eq:Hcal} is converted into the renormalized $\MS$ function $F_2(a)$. The distinction matters because the four-dimensional subtraction removes the endpoint singularity but does not retain all finite terms generated by dimensional regularization. In particular, factors of order $\epsilon$ in the continued propagator, Dirac trace, or integration measure may multiply ultraviolet poles and contribute at order $\epsilon^0$.

Our calculation proceeds by constructing the exchange diagram in $d=4-2\epsilon$, isolating its singular endpoint terms, adding the Yukawa subdivergence and the local Higgs counterterms, and finally taking $\epsilon\to0$. We keep the mass profile fixed under the continuation, as specified in Sec.~\ref{sec:finite}, and use $\operatorname{tr}_D\mathbf 1=4$ throughout.

\subsection{The regulated exchange kernel}

Set $d=2\nu=4-2\epsilon$ (so $\nu=2-\epsilon$) and recall $t=|x-y|^2/P$, $z=1-t$, $a=y_t^2/|\lambda|$, and $L=\ln(\mu R)$. We first define the angular moments appearing after the two position integrals have been reduced to an integral over $t$. For powers $p$ and $q$ of the stereographic factors, their fixed-separation average is
\begin{equation}\label{eq:AppA_moments}
 \mathcal E_{p,q}(t)=2^{-p-q}\frac{\Gamma(d)\Gamma(\nu-p)\Gamma(\nu-q)}{\Gamma(\nu)^2\Gamma(d-p-q)}{}_2F_1(p,q;\nu;1-t).
\end{equation}
These moments are initially defined where the angular integral converges and elsewhere by analytic continuation. The two combinations needed for the exchange graph are
\begin{align}\label{eq:AppA_EW}
 E(t)&=\mathcal E_{\epsilon,\epsilon}(t),\\
 W_\epsilon(t)&=\tfrac12E+\tfrac12\mathcal E_{\epsilon-1,\epsilon+1}\nonumber\\
 &\quad-2t\mathcal E_{\epsilon+1,\epsilon}+t^2\mathcal E_{\epsilon+1,\epsilon+1}.
\end{align}
Here $E$ accounts for the continued angular measure, while $W_\epsilon$ accounts for the orientation-dependent part of the fermion trace.

For completeness, the fermion functions entering the kernel are
\begin{align}\label{eq:AppA_FJ}
 F(t)&=|\Gamma(\nu+i\sqrt a)|^2\Phi_d(t),\\
 J(t)&=\nu F(t)-z\,\partial_t F(t),\\
 J_0(t)&=\nu\Gamma(\nu)^2t^{-\nu},
\end{align}
with $\Phi_d={}_2F_1(\nu+i\sqrt a,\nu-i\sqrt a;\nu+1;z)$ as in Sec.~\ref{sec:finite}. The function $J_0$ represents the zero-mass reference and ensures the false-vacuum subtraction.

The normalized dimensionally regulated exchange diagram can now be written as a single integral,
\begin{equation}\label{eq:AppA_exchange}
 \frac{B_{2,\mathrm{ex}}^{(d)}}{N_c C_Fg_s^2\kappa}
 =\mathcal P_\epsilon\int_0^1\!\dd t\,\cK_\epsilon(t),
\end{equation}
where
\begin{align}\label{eq:AppA_kernel}
 \cK_\epsilon(t)={}&z^{\nu-1}\big\{aF^2[4W_\epsilon+(d-4)zE]\nonumber\\
 &\hspace{16mm}+(d-2)tE(J^2-J_0^2)\big\},
\end{align}
\begin{align}\label{eq:AppA_prefactor}
 \mathcal P_\epsilon={}&-8\pi^2e^{\epsilon(2L+\gamma_E-\ln4\pi)}\nonumber\\[-1mm]
 &\times\frac{2^{3-4\nu}\Gamma(\nu-1)\pi^{1/2-\nu}}{\Gamma(\nu+1)^2\Gamma(\nu+1/2)\Gamma(\nu)}.
\end{align}
The term proportional to $d-4$ in Eq.~\eqref{eq:AppA_kernel} is the evanescent part of the Dirac contraction; its contribution to the finite answer cannot be discarded before the poles are canceled. The remaining dimensional dependence in $\mathcal P_\epsilon$ is likewise needed. As a normalization check, $\cK_0=8H_a$ and $\mathcal P_0=-1/12$, reproducing the four-dimensional bare kernel in Eq.~\eqref{eq:bare}.

\subsection{Endpoint subtraction and analytic add-back}

The ultraviolet divergence occurs at $t\to0$, corresponding to coincident points. To separate the singular pieces from the numerically integrable remainder, define
\begin{align}\label{eq:AppA_subtract}
 \mathcal R_\epsilon(t)={}&\cK_\epsilon(t)-C_pt^{-2+2\epsilon}\nonumber\\
 &-C_\ell t^{-1+2\epsilon}-C_st^{-1+\epsilon}.
\end{align}
The three displayed powers arise from the singular and regular branches of the continued fermion Green function, combined with the angular moments. Their coefficients can be expressed in terms of
\begin{align}\label{eq:AppA_aux}
 A_d&=\Gamma(\nu+1)\Gamma(\nu-1),\\
 B_d&=\frac{|\Gamma(\nu+i\sqrt a)|^2\Gamma(\nu+1)\Gamma(1-\nu)}{|\Gamma(1+i\sqrt a)|^2},\\
 E_0&=2^{-2\epsilon}\frac{\Gamma(2\nu)\Gamma(\nu-2\epsilon)}{\Gamma(\nu)\Gamma(2\nu-2\epsilon)}.
\end{align}
Explicitly, the subtraction coefficients are
\begin{align}\label{eq:AppA_coeffs}
 C_p={}&-2A_d^2E_0a(\nu-2)(2\nu-1),\\
 C_s={}&\frac{4A_dB_dE_0a(2\nu-1)}{\nu},\\
 C_\ell={}&\frac{2A_d^2E_0a(2\nu-1)}{(\nu-2)(3\nu-5)}\nonumber\\
 &\times\big[3a\nu^2-14a\nu+15a+4\nu^4\nonumber\\
 &\hspace{9mm}-28\nu^3+73\nu^2-88\nu+43\big].
\end{align}
The purpose of Eq.~\eqref{eq:AppA_subtract} is not to discard the singular terms: we integrate them analytically and restore them. In dimensional regularization the exchange contribution is therefore evaluated as
\begin{align}\label{eq:AppA_addback}
 \int_0^1\!\dd t\,\cK_\epsilon(t)={}&\int_0^1\!\dd t\,\mathcal R_\epsilon(t)
 +\frac{C_p}{2\epsilon-1}\nonumber\\
 &+\frac{C_\ell}{2\epsilon}+\frac{C_s}{\epsilon}.
\end{align}
The rational terms are the analytic continuations of the subtracted endpoint powers. The remainder $\mathcal R_\epsilon$ retains the nonanalytic angular branches and has an integrable endpoint near $\epsilon=0$. The integral on the right-hand side is thus evaluated without numerically integrating the ultraviolet poles.

\subsection{Counterterm insertions}

The regulated exchange graph alone is not yet renormalized. First, the QCD Yukawa counterterm must be inserted into the dimensionally continued one-loop top-quark functional. With the normalization used in Eq.~\eqref{eq:AppA_exchange}, it contributes
\begin{equation}\label{eq:AppA_yukawa}
 \frac{B_{\mathrm{ct},y_t}}{N_cC_Fg_s^2\kappa}
 =-\frac{6a}{\epsilon}D_1^{(d)}(a),
\end{equation}
where
\begin{equation}\label{eq:AppA_D1}
 D_1^{(d)}=-\frac{2^{2-2\nu}\sqrt\pi\,\Gamma(1-\nu)|\Gamma(\nu+i\sqrt a)|^2}{\Gamma(\nu+1/2)|\Gamma(1+i\sqrt a)|^2}.
\end{equation}
Its expansion begins
\begin{equation}\label{eq:AppA_D1_expansion}
 D_1^{(d)}=\frac{a+1}{3\epsilon}+\frac{8(a+1)}9-\frac{c_0(a)}3+O(\epsilon),
\end{equation}
where $c_0(a)$ is the endpoint coefficient defined in Sec.~\ref{sec:finite}. Equation~\eqref{eq:AppA_yukawa} contains an explicit $1/\epsilon$ factor; hence the unexpanded expression in Eq.~\eqref{eq:AppA_D1} must be retained until it is combined with the exchange graph and other counterterms.

Second, the Higgs wavefunction and quartic counterterms of Eqs.~(21)--(23), integrated over the same dimensionally continued bounce profile, give
\begin{align}\label{eq:AppA_local}
 \frac{B_{\mathrm{ct,loc}}}{N_cC_Fg_s^2\kappa}={}&e^{\epsilon(\ln4-\gamma_E-2L)}\Gamma(1+\epsilon)\nonumber\\
 &\times\bigg[a\left(\frac1{\epsilon^2}-\frac4{3\epsilon}+\frac5{12}\right)\nonumber\\
 &\quad+a^2\left(\frac1{\epsilon^2}+\frac2{3\epsilon}-\frac13\right)\bigg].
\end{align}
These are local terms; they are distinct from the nonlocal exchange graph. In particular, evaluating their integrals in four dimensions before removing the poles would miss finite contributions from the dimensional continuation of the profile.

\subsection{Cancellation of poles and the finite result}

We now combine the three pieces. In units of $N_cC_Fg_s^2\kappa$, the complete regulated expression is
\begin{align}\label{eq:AppA_total}
 \mathcal B_\epsilon(a,L)={}&\mathcal P_\epsilon\bigg[\int_0^1\dd t\,\mathcal R_\epsilon(t)
 +\frac{C_p}{2\epsilon-1}\nonumber\\
 &\quad+\frac{C_\ell}{2\epsilon}+\frac{C_s}{\epsilon}\bigg]
 -\frac{6a}{\epsilon}D_1^{(d)}(a)\nonumber\\
 &+\frac{B_{\mathrm{ct,loc}}}{N_cC_Fg_s^2\kappa}.
\end{align}
Only after forming this combination do we expand around $\epsilon=0$. The coefficients of $\epsilon^{-2}$ and $\epsilon^{-1}$ cancel. The finite term is
\begin{equation}\label{eq:AppA_limit}
 \lim_{\epsilon\to0}\mathcal B_\epsilon(a,L)
 =F_2(a)+c_1(a)L+c_2(a)L^2,
\end{equation}
with $F_2(a)$ in Eq.~\eqref{eq:result}. At $L=0$ the four-dimensional subtracted integral contributes $\cH(a)$; the remaining finite pieces of Eq.~\eqref{eq:AppA_total} yield precisely the matching terms in Eq.~\eqref{eq:result}. The cancellation of poles tests the renormalization bookkeeping, while the finite coefficients depend on the specified dimensional continuation and counterterm prescription. The associated numerical evaluations are documented in the accompanying code. They share the same underlying exchange kernel and do not constitute an independent derivation of the diagram from the original Feynman rules.

\section{Endpoint series, matching map, and data products}\label{app:numerics}
The endpoint recursion for the un-subtracted fermion coefficient is
\begin{align}
 b_{n+1}&=\frac{(n+2)^2+a}{(n+1)(n+2)}b_n,\\
 c_{n+1}&=\frac{[(n+2)^2+a]c_n+(2n+4)b_n-(2n+3)b_{n+1}}
 {(n+1)(n+2)}.
\end{align}
For the finite integral, subtraction and series integration are performed before converting quantities subject to cancellation to ordinary floating point. For the nonlinear combinations, the exact null-space weights are constructed at high precision and combined before the ordinary angular quadrature. No ultraviolet counterterm is inserted into that convergent combination. The logarithmic endpoint is varied explicitly; the finest-grid agreement is reported together with its observed tail sensitivity rather than as a rigorous bound.

The matching interpolation uses the dimensionless deviations
\begin{align}
\delta_t&=(M_t-172.5\,\mathrm{GeV})/\mathrm{GeV},\\
\delta_h&=(M_h-125.25\,\mathrm{GeV})/(0.1\,\mathrm{GeV}),\\
\delta_S&=1000[\alpha_s(M_Z)-0.1179].
\end{align}
As an example, the published top map used in the code is~\cite{Alam}
\begin{align}
 \frac{y_t}{y_{t0}}={}&1+0.006352\delta_t-0.000776\delta_S
 -2.36\times10^{-6}\delta_h\nonumber\\
 &+8.9\times10^{-7}\delta_t^2-1.23\times10^{-6}\delta_S^2,
\end{align}
with all unvaried physical-input deviations set to zero. The remaining twelve equations, their reference vector, and domain rejection are explicit in \texttt{matching07.py}. The code does not interpret its polynomial interpolation error as a theory covariance.

\section{Small- and large-mass limits of the subtracted kernel}\label{app:limits}

The limiting expressions for $\cH(a)$ quoted in Sec.~\ref{sec:checks} provide checks on the finite matching in Eq.~\eqref{eq:span}. Here we explain how the weak-background expansion is treated and derive the subtracted Mellin identity used at large $a$. The function $\cH(a)$ is the finite, four-dimensional endpoint-subtracted exchange integral; it is not yet the complete $\MS$ result $F_2(a)$.

\subsection{Weak-background limit}

For $a\to0$, we expand the source-normalized fermion coefficients and the subtracted exchange kernel in $a$, combining terms with a common analytic regulator before taking the finite part. The relevant endpoint integrals reduce to beta functions and derivatives of beta functions with respect to their first argument. We define $\operatorname{FP}_{\delta=0}$ to mean the coefficient of $\delta^0$ in the Laurent expansion about $\delta=0$, rather than an ordinary limit. For nonnegative integer $n$,
\begin{align}
 &\operatorname{FP}_{\delta=0}B(p,-n+\delta)\nonumber\\
 &\quad=\frac{(-1)^n}{n!}\prod_{j=1}^n(p-j)
 [H_n-\gamma_E-\psi(p-n)],
\end{align}
where $H_n=\sum_{j=1}^n j^{-1}$ (and $H_0=0$). Differentiation with respect to $p$ generates the factors of $\ln t$ in the endpoint expansion. A second integral required in the reduction is
\begin{equation}
 \int_0^1\!\dd t\,t^{p-1}\operatorname{Li}_2(t)
 =\frac{\zeta(2)}p-\frac{\psi(p+1)+\gamma_E}{p^2}.
\end{equation}
The regulator must be removed only after the singular pieces of the full subtracted integrand have been combined. In the retained calculation, the relevant Laurent contributions sum to $7/4+6\zeta(3)$ before the overall factor $-2/3$, giving
\begin{equation}
\cH'(0)=-\frac76-4\zeta(3).
\end{equation}
The calculation also uses the pointwise identities $2U_0-(1-t)U_0'=t^{-2}$ and $I'=tU_0$ as algebraic checks. This is a test of the weak-background behavior of $\cH$; the comparison with the known scalar-density correlator fixes the small-$a$ coefficient of the fully matched $F_2$ in the main text.

\subsection{Large-mass limit and the subtracted Mellin integral}

At $a\gg1$, the leading contribution to the exchange kernel comes from separations $t$ of order $1/a$. Setting $s=at$ and taking the source-normalized large-$a$ limit reduces the fermion functions to modified Bessel functions $K_1$ and $K_2$. The relevant Mellin integral is
\begin{align}\label{eq:mellin}
 I(\eta)&=\int_0^\infty\!\dd s\,s^\eta
 \left[\frac{4K_2(2\sqrt s)^2+8K_1(2\sqrt s)^2}{s}
 -\frac1{s^3}\right]\nonumber\\
 &=\frac{3\eta\Gamma(\eta)^4}{(\eta-2)\Gamma(2\eta)},
 \qquad 0<\Rea\eta<2.
\end{align}
The $1/s$ in the Bessel term and the $s^{-3}$ subtraction are both essential. To establish the convergence strip, use the small-$s$ expansions
\begin{align}
 K_2(2\sqrt s)&=\frac{1}{2s}-\frac12+O(s\ln s),\\
 K_1(2\sqrt s)&=\frac{1}{2\sqrt s}+O(\sqrt s\ln s).
\end{align}
The leading $s^{-3}$ term cancels the explicit subtraction, and the $s^{-2}$ terms cancel between the $K_2^2$ and $K_1^2$ pieces. More precisely, the bracket in Eq.~\eqref{eq:mellin} behaves as
\begin{equation}
 \frac{3\ln s+6\gamma_E-3/2}{s}+O(\ln^2s)
 \qquad(s\to0).
\end{equation}
Hence the combined integrand is integrable at the origin for $\Rea\eta>0$. At large $s$, the Bessel functions decay exponentially, while the subtracted power leaves $-s^{\eta-3}$; convergence therefore requires $\Rea\eta<2$.

To derive the closed form, start from the standard Bessel-square Mellin transform (see, e.g., the Mellin--Barnes representation of products of modified Bessel functions in the NIST Digital Library of Mathematical Functions),
\begin{align}
 &\int_0^\infty\!\dd x\,x^{2\eta-1}K_\rho(x)^2\nonumber\\
 &\quad=\frac{2^{2\eta-3}\Gamma(\eta)^2
 \Gamma(\eta+\rho)\Gamma(\eta-\rho)}{\Gamma(2\eta)},
\end{align}
valid for $\Rea\eta>|\Rea\rho|$.
The change of variables $x=2\sqrt s$ gives, for the separately convergent Bessel integrals,
\begin{align}
 &4\!\int_0^\infty\!\dd s\,s^{\eta-1}K_2(2\sqrt s)^2
 +8\!\int_0^\infty\!\dd s\,s^{\eta-1}K_1(2\sqrt s)^2\nonumber\\
 &\quad=\frac{\Gamma(\eta)^2}{\Gamma(2\eta)}
 \left[\Gamma(\eta+2)\Gamma(\eta-2)
 +2\Gamma(\eta+1)\Gamma(\eta-1)\right]\nonumber\\
 &\quad=\frac{3\eta\Gamma(\eta)^4}
 {(\eta-2)\Gamma(2\eta)}.
\end{align}
The separate $K_2$ and $K_1$ integrals initially require $\Rea\eta>2$ and $\Rea\eta>1$, respectively. Their sum is analytically continued to the convergence strip of the \emph{combined} subtracted expression. The pure-power subtraction must use the original measure $s^\eta\dd s$, so its integrand is $s^{\eta-3}$, not $s^{\eta-4}$. Splitting at $s=1$ yields
\begin{equation}
 \int_0^1\!\dd s\,s^{\eta-3}=\frac1{\eta-2},\qquad
 \int_1^\infty\!\dd s\,s^{\eta-3}=-\frac1{\eta-2}.
\end{equation}
These integrals converge in different half-planes and are \emph{not} simultaneously convergent ordinary integrals. Their meromorphic continuations cancel, defining the subtraction consistently and producing Eq.~\eqref{eq:mellin} on $0<\Rea\eta<2$.

The Mellin representation organizes powers of $\ln s$ through derivatives with respect to $\eta$. Together with the other terms of the source-normalized limiting kernel and its endpoint subtraction, it yields the large-$a$ result quoted in the main text,
\begin{equation}
 \frac{\cH(a)}{a^2}=\ln^2a+(4\gamma_E-1)\ln a
 +4\gamma_E^2-2\gamma_E+\frac12+o(1).
\end{equation}
This is a leading large-mass asymptotic, not a derivative expansion that remains valid throughout the far tail of the bounce.

\subsection{Numerical check and scope}

To check the Mellin identity numerically, the complete subtracted integrand is integrated as a single expression. The leading small-$s$ logarithm and the large-$s$ power tail can be integrated analytically outside finite cutoffs, avoiding cancellation between separately divergent Bessel terms. The recorded checks use $\eta=3/4,5/4,3/2,7/4$, all within the convergence strip, and compare the integrals with Eq.~\eqref{eq:mellin}. The corresponding closed-form values are approximately $-4.57997119$, $-2.53873950$, $-2.77582624$, and $-4.50840914$.

The weak- and strong-background limits constrain the allowable finite matching coefficients, but they do not independently reconstruct every finite counterterm of the full dimensionally regulated exchange graph. The finite $\MS$ normalization is determined by the combination described in Appendix~\ref{app:dim}; these limiting checks provide complementary consistency tests.

\onecolumngrid
\section{Known local two-loop terms used as size diagnostics}\label{supp:local}
This section specifies the additional calculation introduced in response to the phenomenological concerns. It transcribes Eqs.~(107)--(110) of Buttazzo et al.~\cite{Buttazzo}, taking $\lambda=0$ \emph{inside the loop potential only}. The external quartic bounce keeps its nonzero negative $\lambda$. The choice is Landau gauge, and the background field is the renormalized field at the fixed scale $\mu$; thus the source's RG factor $e^{4\Gamma}$ is set to one rather than duplicated on top of the running and determinants. Terms beyond the stated approximation remain omitted. Write $g=g_2$, $p=g_Y$, $y=y_t$, $s_g=g_s$ and $w=\ln(h^2/\mu^2)$. Define
\begin{align}
r_t&=\ln(y^2/2)+w,\qquad r_W=\ln(g^2/4)+w,\\
r_Z&=\ln[(g^2+p^2)/4]+w,\\
r_{tW}&=[\ln(y^2/2)-\ln(g^2/4)][\ln(y^2/2-g^2/4)+w],\\
X_t&=\Xi\!\left(\frac{g^2+p^2}{2y^2}\right),\qquad X_W=\Xi\!\left(\frac{g^2+p^2}{g^2}\right),\\
D_W&=\operatorname{Li}_2\!\left(\frac{g^2}{2y^2}\right).
\end{align}
The validated domain has $g^2<2y^2$ and both arguments of $\Xi$ in $(0,4)$. In this domain, the principal-branch expression
\begin{align}
\Xi(z)&=\sqrt{z^2-4z}\left[2\ln^2v-\ln^2z-4\operatorname{Li}_2(v)+\frac{\pi^2}{3}\right],\\
v&=\frac{z-\sqrt{z^2-4z}}{2z}
\end{align}
is real. The implementation checks it against
\begin{equation}
\Xi(z)=-4\sqrt{z(4-z)}\,\operatorname{Cl}_2\!\left(2\arcsin\frac{\sqrt z}{2}\right),\quad
\operatorname{Cl}_2(\theta)=\Im\operatorname{Li}_2(e^{i\theta}).
\end{equation}
No unvalidated branch continuation is performed outside the stated coupling domain. In $V_2=\kappa^2h^4 E(w)/4$, the full explicit leading-small-$\lambda$ expression used is the sum of the following terms:
\allowdisplaybreaks[3]
\begin{align}
E_s={}&8s_g^2y^4(3r_t^2-8r_t+9),\\
E_{y^6}={}&\frac{y^6}{2}[-6r_tr_W-3r_t^2+48r_t-6r_{tW}-69-\pi^2],\\
E_{y^2g^4}={}&\frac{3y^2g^4}{16}[8r_W+4r_Z-3r_t^2-6r_tr_Z-12r_t+12r_{tW}+15+2\pi^2],\\
E_{y^2p^4}={}&\frac{y^2p^4}{48}[27r_t^2-54r_tr_Z-68r_t-28r_Z+189],\\
E_{y^2g^2p^2}={}&\frac{y^2g^2p^2}{8}[9r_t^2-18r_tr_Z+4r_t+44r_Z-57],\\
E_{g^6}={}&\frac{g^6}{192}[36r_tr_Z+54r_t^2-414r_Wr_Z+69r_W^2+1264r_W\nonumber\\
&\hspace{21mm}+156r_Z^2+632r_Z-144r_{tW}-2067+90\pi^2],\\
E_{g^4p^2}={}&\frac{g^4p^2}{192}[12r_tr_Z-6r_t^2-6r_W(53r_Z+50)+213r_W^2\nonumber\\
&\hspace{21mm}+4r_Z(57r_Z-91)+817+46\pi^2],\\
E_{g^2p^4}={}&\frac{g^2p^4}{576}[132r_tr_Z-66r_t^2+306r_Wr_Z-153r_W^2-36r_W\nonumber\\
&\hspace{21mm}+924r_Z^2-4080r_Z+4359+218\pi^2],\\
E_{p^6}={}&\frac{p^6}{576}[6r_Z(34r_t+3r_W-470)-102r_t^2-9r_W^2+708r_Z^2+2883+206\pi^2],\\
E_{y^4}={}&\frac{y^4}{6}[4p^2(3r_t^2-8r_t+9)-9g^2(r_t-r_W+1)],\\
E_D={}&\frac34(g^6-3g^4y^2+4y^6)D_W,\\
E_{X_t}={}&\frac{y^2X_t}{48}\left[9g^4-6g^2p^2+17p^4+2y^2\left(7p^2-73g^2+\frac{64g^4}{g^2+p^2}\right)\right],\\
E_{X_W}={}&\frac{g^2X_W}{64}\left[18g^2p^2+p^4-51g^4-\frac{48g^6}{g^2+p^2}\right].
\end{align}
Every term is taken from the cited published potential. In the reported decomposition the gaugeless Yukawa function is the independent known limit~\cite{Martin2014}
\begin{equation}
E_Y=3y^6\left[-\frac32r_t^2+8r_t-\frac{23}{2}-\frac{\pi^2}{6}\right],
\end{equation}
and the electroweak/mixed remainder is defined as $E-E_s-E_Y$. The decomposition is a diagnostic definition, not a division into separate gauge-invariant observables.

\subsection{Analytical profile integration}
The required integral is simplest after $z=(1+\rho^2)^{-1}$, $\rho=r/R$:
\begin{equation}
\int\dd^4x\,h_b^4/4=\frac{8\pi^2}{3\lambda^2},\qquad
\dd\mathcal W=6z(1-z)\dd z.
\end{equation}
The normalized moments are $\langle\ln z\rangle=-5/6$ and $\operatorname{Var}(\ln z)=13/36$. Consequently
\begin{equation}
\bar w=\ln(8/|\lambda|)-2L-5/3,\qquad \operatorname{Var}(w)=13/9.
\end{equation}
Since $E(w)$ is quadratic, fitting its three coefficients at $w=-1,0,1$ is exact algebra, not an approximation to the field dependence. Direct radial integration of the original logarithmic expression provides a separate numerical check. At the benchmark endpoint, the non-QCD total is $7.76846$ action units. Its real first-$\lambda$ gaugeless correction is estimated as follows. With $T=y_t^2h^2/2$, $H=3\lambda h^2$, and $G=\lambda h^2$, Eq.~(4.35) of Ref.~\cite{Martin2014} contains
\begin{align}
V_{2,Y}^{(1\lambda)}=N_cy_t^2\kappa^2\bigg\{TH\bigg[&\frac92+4\ell_t-\frac32\ell_t^2+(1-3\ell_t)\ln\frac HT\bigg]\nonumber\\
+TG\bigg[&\frac32+\frac{\pi^2}{3}+2\ell_t-\frac32\ell_t^2+3(1-\ell_t)\ln\frac GT\bigg]\bigg\}.
\end{align}
For negative $\lambda$, we use $\Re\ln(H/T)=\ln|H/T|$ and similarly for $G/T$ solely to estimate its real local contribution. The endpoint gives $H/T=-0.32056$, $G/T=-0.10685$, and an integrated real term $-0.77307$. This is one truncation diagnostic, not the complete finite-$\lambda$ potential or a decay rate obtained from an imaginary potential.

\subsection{Independent local-potential RG identity}
The one-loop coefficient is
\begin{equation}
E_1=-3y^4(r_t-3/2)+\frac{3g^4}{8}(r_W-5/6)+\frac{3(g^2+p^2)^2}{16}(r_Z-5/6).
\end{equation}
Extracting loop factors, the one-loop beta coefficients are
\begin{equation}
b_s=-7s_g^3,\quad b_g=-19g^3/6,\quad b_p=41p^3/6,\quad
b_y=y(9y^2/2-8s_g^2-9g^2/4-17p^2/12).
\end{equation}
With $\gamma_1=9g^2/4+3p^2/4-3y^2$, the leading-small-$\lambda$ two-loop quartic coefficient is
\begin{align}
b_{\lambda,2}={}&-32s_g^2y^4+30y^6-\frac83p^2y^4
+y^2\left(-\frac94g^4-\frac{19}{4}p^4+\frac{21}{2}g^2p^2\right)\nonumber\\
&+\frac{305}{16}g^6-\frac{379}{48}p^6-\frac{289}{48}g^4p^2-\frac{559}{48}g^2p^4.
\end{align}
The check is
\begin{equation}
-2\partial_wE+\sum_{i=s,g,p,y}b_i\partial_iE_1+\gamma_1(4E_1+2\partial_wE_1)+b_{\lambda,2}=0.
\end{equation}
Complex-step coupling derivatives and independent loop beta polynomials test this identity at three scales, three radii, and three common logarithms. This RG identity constrains the logarithms; the following separate calculation checks the finite constants.

\subsection{Separate verification of the finite electroweak constants}\label{sec:finiteEWcheck}
All non-logarithmic coefficients in Ref.~\cite{Buttazzo}, Eq.~(107), are separately transcribed into a coefficient table. The production implementation uses complex dilogarithms and extracts the quadratic dependence on $w$ from three evaluations. The checking implementation instead uses the monomial vector
\begin{equation}
 (r_t^2,r_t r_W,r_t r_Z,r_W^2,r_Wr_Z,r_Z^2,r_t,r_W,r_Z,r_{tW},1,\pi^2),
\end{equation}
with an independently transcribed coefficient row for each coupling structure. For every quadratic product, $r_i r_j$ is averaged as $(\bar w+c_i)(\bar w+c_j)+13/9$. Linear and constant terms need no variance contribution. The sunset function is evaluated without the production complex-dilogarithm routine:
\begin{align}
 \Xi(z)&=-4\sqrt{z(4-z)}\,\operatorname{Cl}_2(\theta),
 &\theta&=2\arcsin(\sqrt z/2),\quad 0<z<4,\\
 \operatorname{Cl}_2(\theta)&=-\int_0^\theta\ln\left(2\sin\frac v2\right)\dd v.
\end{align}
The additional real dilogarithm is independently obtained from
$\operatorname{Li}_2(z)=-\int_0^1\ln(1-zv)\,\dd v/v$ for $0<z<1$.
Both integrals use 50-decimal working precision before conversion to the comparison precision. The same explicit Landau-gauge, leading-small-$\lambda$ approximation and fixed renormalized-field convention are used on both sides. At the main benchmark endpoint, with $\mu=R^{-1}$, the separately evaluated actions are
\begin{center}\begin{tabular}{lr}\toprule
Local contribution&Action\\\midrule
QCD&$10.3558991537$\\
Gaugeless top Yukawa&$-0.8534572528$\\
Electroweak and mixed remainder&$8.6219157503$\\
Total non-QCD&$7.7684584976$\\\bottomrule
\end{tabular}\end{center}
Across $Q=10^{16},3.5\times10^{16},Q_{\max}$ GeV and $\mu R=1/2,1,2$, the largest action discrepancy is below $3\times10^{-13}$. A separate radial integration of the original logarithmic source expression gives $8.621915750335631$ for the central electroweak/mixed remainder. These comparisons test finite transcription and numerical realization of the published potential; they are neither a fresh derivation of that potential from diagrams nor an execution of the SMDR potential routines. The electroweak/mixed decomposition remains a gauge-dependent diagnostic as specified above.

\subsection{Source-based cross-check of the SMDR two-loop potential}
\label{sec:smdr-source}
As a complementary check of the nonlogarithmic coefficients, we evaluated the \texttt{V2hat0} expression of the published SMDR v1.3 source~\cite{SMDRcode} using the analytical vacuum-integral functions given in TSIL~\cite{TSIL}. The independent implementation reproduces the algebraic source expression and evaluates those functions with \texttt{mpmath}. This comparison uses a different algebraic organization than the Buttazzo coefficient table, but is not an external human audit or a second two-loop Feynman-diagram derivation. Neither the compiled SMDR program nor the TSIL library was executed. This verifies the stated algebraic implementation against published expressions, not the full electroweak two-loop effective action or its inhomogeneous bounce contribution.

The loop calculation is taken in Landau gauge with the SMDR \emph{scalar squared-mass variables} $h_{\rm SMDR}=G_{\rm SMDR}=0$ and zero quartic coupling inside the leading-small-$\lambda$ loop expressions. These variables must not be confused with the external Higgs field $h_b(r)$, which remains nonzero, or the negative external quartic, retained to define the bounce and its profile integrals. In this limit the local two-loop coefficient is a quadratic polynomial $E(w)$ of $w=\ln(h_b^2/\mu^2)$, and its radial average uses $\langle w^2\rangle=\bar w^2+13/9$. The source-based check gives
\begin{center}
\begin{tabular}{lr}\toprule
Local two-loop contribution&Action at $Q_{\max}$\\\midrule
QCD&$10.3558991537$\\
All non-QCD contributions&$7.7684584976$\\
Gaugeless Yukawa component&$-0.8534572528$\\
Electroweak and mixed remainder&$8.6219157503$\\\bottomrule
\end{tabular}
\end{center}
The maximum absolute difference against the package evaluation over nine choices of $Q$ and $\mu R$ is $2.92\times10^{-13}$. A separately evaluated direct radial integral approaches the analytical non-QCD value with discrepancies $8.44\times10^{-7}$, $6.08\times10^{-8}$, and $4.27\times10^{-9}$ for $80$, $160$, and $320$ nodes respectively. This sequence is evidence of quadrature convergence, not a rigorous error bound. The script and execution record are included in the package's source-based verification directory under a GPL notice, alongside exact links to the upstream SMDR and TSIL sources. The result verifies a previously known \emph{local} approximation and does not change or independently rederive the finite inhomogeneous top--gluon function.

\section{QCD after leading-gravity reweighting}\label{sec:gravityfollowup}
With the main paper's curvature convention, take the known leading insertion~\cite{Salvio}
\begin{equation}
G_{\xi_h}(Q)=\frac{32\pi^2(1+6\xi_h)^2Q^2}{45\lambda(Q)^2\overline M_{\rm Pl}^{\,2}},
\qquad\overline M_{\rm Pl}=2.435\times10^{18}\ {\rm GeV}.
\end{equation}
At $\mu R=1$, define the positive radius weight $w_0(Q)=2\pi^2Q^4\exp[-B_0-B_1^{\rm corr}]$ and
\begin{align}
 \gamma_g&=\int_{\mathcal D}\dd\ln Q\,w_0(Q)e^{-G_{\xi_h}(Q)},\\
 \gamma_{g+tg}&=\int_{\mathcal D}\dd\ln Q\,w_0(Q)e^{-G_{\xi_h}(Q)-B_{2,tg}(Q)},\\
 \Delta_g&=\log_{10}\frac{\gamma_{g+tg}}{\gamma_{1L+tg}},
 &\Delta_{tg}^{(g)}&=\log_{10}\frac{\gamma_{g+tg}}{\gamma_g}.
\end{align}
The physical radius domain, matching boundary, scale, and constant $\xi_h$ are the same in numerator and denominator. The first difference measures gravity on the QCD-corrected action; the second measures QCD after gravity has changed the weight. The values are
\begin{center}\begin{tabular}{rrrrr}\toprule
$\xi_h$&$\Delta_g$&$\Delta_{tg}^{(g)}$&$Q_{\rm peak}/(10^{16}\,{\rm GeV})$&$h_{\rm peak}/\overline M_{\rm Pl}$\\\midrule
$-1/6$&$0.00$&$-4.84$&$8.10$&$1.000$\\
$-0.1$&$-5.82$&$-4.92$&$7.06$&$0.873$\\
$0$&$-18.27$&$-5.38$&$3.54$&$0.440$\\
$0.1$&$-27.08$&$-5.68$&$2.43$&$0.303$\\
$1/6$&$-31.88$&$-5.83$&$2.02$&$0.252$\\
\bottomrule\end{tabular}\end{center}
The 4097- versus 8193-node comparisons differ by less than $5\times10^{-10}$ decades in $\Delta_{tg}^{(g)}$. The peak fields displayed to three decimals are derived from grid maxima after including both insertions; rounding can differ slightly from continuous optimization. For example, at $\xi_h=-0.1$ the sampled ratio $h_{\rm peak}/\overline M_{\rm Pl}=0.872570$ and the continuously optimized ratio $0.872483$ differ only at this presentation level. The earlier diagnostic already included the QCD term in its peak calculation; this is not a new physical effect. The common running trajectory is freshly integrated; the validated one-loop and $F_2$ interpolations are retained. This is still a leading-action insertion into the flat-space family. Curved-space determinants, mixed QCD--gravity diagrams, the running of $\xi_h$, and a solution of the coupled Einstein--Higgs equations are not supplied. In particular, the vanishing insertion at $\xi_h=-1/6$ does not remove general ultraviolet effects.

\end{document}